\documentclass[10pt,journal,twoside]{IEEEtran}

\usepackage{amsmath,amssymb,amsthm,bm}
\usepackage{graphicx}
\usepackage{booktabs}
\usepackage{algorithm}
\usepackage{algpseudocode}
\usepackage{tikz}
\usetikzlibrary{arrows.meta,positioning,fit}
\usepackage[hidelinks]{hyperref}

\newtheorem{theorem}{Theorem}
\newtheorem{proposition}{Proposition}
\newtheorem{lemma}{Lemma}
\newtheorem{corollary}{Corollary}
\theoremstyle{definition}
\newtheorem{definition}{Definition}
\newtheorem{remark}{Remark}
\newtheorem{example}{Example}

\newcommand{\Xc}{\mathcal{X}}
\newcommand{\Yc}{\mathcal{Y}}
\newcommand{\Zc}{\mathcal{Z}}
\newcommand{\Zhc}{\hat{\mathcal{Z}}}
\newcommand{\Zh}{\hat{Z}}
\newcommand{\zh}{\hat{z}}
\newcommand{\pzh}{p(\zh)}
\newcommand{\KL}[2]{D_{\text{KL}}\!\left(#1\,\middle\|\,#2\right)}
\newcommand{\chisq}[2]{\chi^{2}\!\left(#1\,\middle\|\,#2\right)}
\newcommand{\Enc}{p(z|x)}
\newcommand{\Ex}[2]{\mathbb{E}_{#1}\!\left[#2\right]}

\begin{document}

\title{Semantic Communication over Noisy Channels: Semantics-Native Speaker–Listener Design}

\author{Hyowoon Seo,~\IEEEmembership{Senior~Member,~IEEE}, Kisong Lee,~\IEEEmembership{Senior~Member,~IEEE}, Sang-Hyo Kim,~\IEEEmembership{Member,~IEEE}, and Mehdi Bennis,~\IEEEmembership{Fellow,~IEEE}%
%\thanks{This work was supported in part by the National Research Foundation of Korea (NRF) grant funded by the Korea government (MSIT) (No.~XXXX) and in part by the Institute of Information \& Communications Technology Planning \& Evaluation (IITP) grant funded by the Korea government (MSIT) (No.~XXXX). \textit{(Corresponding author: Hyowoon Seo.)}}%
\thanks{H. Seo, K. Lee and S.-H. Kim are with the Department of Electrical and Computer Engineering, Sungkyunkwan University, Suwon 16419, South Korea (e-mail: hyowoonseo@skku.edu; kslee851105@gmail.com; iamshkim@skku.edu).}%
\thanks{M. Bennis is with the Centre for Wireless Communications, University of Oulu, 90014 Oulu, Finland (e-mail: mehdi.bennis@oulu.fi).}}

\maketitle

\begin{abstract}
In task-oriented semantic communication, a speaker and a listener may be constructed separately from their own knowledge, as in semantics-native communication (SNC), but such formulations typically assume that the listener sees the codeword. We place a discrete memoryless channel between them and ask how the speaker should be designed when the listener sees only a noisy observation. The optimal listener averages the codeword-conditioned interpretation over the channel posterior. As a result, the speaker's optimality conditions take a Blahut--Arimoto form in which distortion is measured against a channel-averaged listener, plus an interpretation-instability term whose leading-order behavior is an average $\chi^2$ spread. For channel-information weights up to one, the iteration is monotone without damping. We then ask which of the terms added to the bottleneck update actually matter. A channel-information reward from prior formulations does not improve the task--rate tradeoff with a single receiver, and interpretation instability changes the speaker's choice only through codeword-dependent variation not captured by the distortion. The gain over the bottleneck comes instead from this channel-averaged distortion. Experiments show that worse channels shrink the effective codebook, and over $16$-QAM the posterior-preserving listener improves accuracy by $16.3$ percentage points over hard demodulation at $-3$~dB, a gain that is larger and persists to higher SNR under Rayleigh fading.
\end{abstract}


\IEEEpeerreviewmaketitle

\section{Introduction}
\label{sec:intro}
%==================================================================

\IEEEPARstart{S}{emantic} communication seeks to convey information that is useful for a task rather than reproduce a source in its entirety. The idea goes back to Weaver's distinction between the technical and semantic levels of communication~\cite{shannon1949} and to early attempts at a theory of semantic information~\cite{carnap1952}, and it has been revisited as a design principle for goal-oriented systems beyond 5G~\cite{strinati2021,kountouris2021,gunduz2023} and, more recently, for communication among intelligent agents~\cite{seo_agentic,seo2026reasoning}. When the receiver must infer an intention, make a decision, or act on an observation, errors in a transmitted representation need not have equal consequences, and accurate recovery of the representation does not by itself imply accurate inference. A design should therefore account for how the receiver interprets what the channel delivers.

We study such interpretation between separately constructed agents through the semantics-native communication (SNC) framework~\cite{seo2023snc}. In SNC, a speaker observes a source and chooses a codeword, and a listener infers a task variable from what it receives. Each agent is built from its own knowledge base. This is a joint model of source and task, through which the agent also reasons about the other. The speaker's objective is of bottleneck type. It trades the source information its codeword retains against the task-relevant information available to the listener. This separation reflects the fact that two agents rarely share an end-to-end training pipeline in practice. An encoder and a decoder trained jointly have no natural counterpart when the agents are built by different parties or hold different knowledge bases~\cite{seo2024bicr}. The model used in this paper is fully specified below and assumes no prior familiarity with SNC. The existing SNC formulation, however, leaves out something that every deployed link has to face, namely a physical channel between the agents. Other speaker--listener models share this omission.

Over a noisy link the listener observes a channel output rather than the codeword. A conventional receiver decides on a codeword and passes the decision to the semantic interpreter. Such a hard decision is convenient, but it discards the posterior uncertainty over alternative codewords, which may carry different interpretations. The receiver question is thus how channel uncertainty should be combined with the listener's codeword-dependent semantic model. Bayesian marginalization is the natural candidate, and we establish its role for the task-oriented objective.

The channel also changes the speaker's problem. Since a codeword can lead to several observations and, in turn, to different listener responses, optimizing the speaker against a listener that sees the codeword without error is no longer appropriate. A consistent formulation should characterize the listener for a given speaker and use the resulting channel-dependent response in the speaker update. This paper studies these linked questions in a finite-alphabet speaker--listener setting, including how channel uncertainty interacts with semantic distinctions among codewords and with differences between the agents' knowledge bases.

\subsection{Related Work}

\subsubsection{Semantic and task-oriented communication}
Learned semantic transceivers such as DeepSC~\cite{xie2021deepsc} and deep joint source--channel coding~\cite{bourtsoulatze2019} train an encoder and a decoder through a differentiable channel model. Digital task-oriented schemes add discrete representations, modulation mappings, or bottleneck-inspired objectives~\cite{oord2017,huh2024ujscc,shao2022ib}, and related designs combine feature compression with channel equalization~\cite{seon2025drfc} or co-design semantic communication with control~\cite{girgis2024codesign}. These methods establish practical approaches to task inference over noisy links, but the receiver is a parameterized architecture whose structure is fixed in advance. We instead ask what listener distribution follows from the task-relevance objective for a fixed speaker, and what that implies for receiver design. The robust information bottleneck (RIB)~\cite{xie2023rib} is closest to our setting, since it measures task relevance after the channel, and its DT-JSCC implementation is the closest digital system. Our formulation differs in its pre-channel compression term $I(X;Z)$ and in separate weights for compression and channel information, which define a different tradeoff. RIB is also solved by variational training, which leaves the structure of the optimal speaker implicit. We obtain this structure in closed form, including the channel-averaged listener and the Jensen-gap penalty, and use it to show that the channel-information reward of prior formulations adds no measurable benefit with a single receiver.

\subsubsection{Information bottleneck}
The information bottleneck (IB)~\cite{tishby1999} preserves information about a task variable while limiting information about the observation, and its self-consistent conditions lead to alternating algorithms of the Blahut--Arimoto type~\cite{blahut1972,arimoto1972,csiszar1984}. Extensions include Gaussian, discrete and variational formulations~\cite{chechik2005,slonim2000,alemi2017,achille2018}, and its phase transitions have been related to the spectral structure of the source~\cite{wu2020learnability}. Distributed bottleneck models address rate constraints among terminals~\cite{zaidi2020,estella2021}. The conventional IB does not place a stochastic channel between the representation and its interpretation, and a rate constraint does not by itself characterize the listener's posterior after such a channel. Our speaker update retains the Blahut--Arimoto form, but the channel enters it through a channel-averaged listener and an additional Jensen-gap term.

\subsubsection{Speaker--listener models}
Modeling communication as an exchange between a speaker that anticipates a listener and a listener that reasons about the speaker has a long history in pragmatics, where the rational speech act framework treats interpretation as recursive probabilistic inference~\cite{goodman2016rsa}, and in emergent communication between learning agents~\cite{lazaridou2017}. SNC~\cite{seo2023snc} brings this structure to communication system design, with speaker and listener policies built from local knowledge through contextual reasoning, which motivates examining both receiver uncertainty and knowledge-base mismatch. These models assume that the listener observes the speaker's message itself. The original SNC formulation~\cite{seo2023snc} accordingly provides neither an optimal listener conditioned on a channel observation nor the corresponding channel-aware speaker update, and these are the aspects extended here.

Soft-decision reception is a classical idea in coding theory. Our interest lies one step upstream. When the speaker is optimized against a listener whose response depends on the channel, its update acquires new terms, and we ask which of them actually change the design.

\subsection{Main Contributions}
\begin{itemize}
    \item \textbf{Channel-aware speaker optimization.}
    Each codeword is scored against a channel-averaged listener, defined as the normalized geometric mean of the interpretations the codeword can produce after the channel, and the gap to the arithmetic mean enters as an extra penalty. The classical bottleneck is recovered for codeword-identifying channels with $\gamma=0$. For $\gamma\le1$, the update is a block coordinate descent on a joint surrogate and needs no damping.

    \item \textbf{What channel awareness consists of.}
    The gain over the bottleneck comes from scoring codewords against the channel-averaged listener. The channel-information reward of prior noisy-channel bottleneck formulations adds no measurable benefit with a single receiver, as the data processing inequality suggests and the exact frontier confirms. Interpretation instability behaves as an average $\chi^2$ spread and moves the speaker only through codeword-dependent variation that the distortion does not capture.

    \item \textbf{Receiver structure and evaluation.}
    For any speaker, the optimal listener inverts the channel and then applies the speaker-induced interpretation, which fixes the receiver and serves as the starting point of the speaker analysis. We evaluate the formulation in exact and variational experiments, including a $16$-QAM system under AWGN and Rayleigh fading, and we bound and measure the cost of mismatched knowledge bases.
\end{itemize}

The paper proceeds from the receiver to the transmitter. We first set up the model and the objective, and then characterize the optimal listener together with the distortion it induces at the speaker. The speaker's optimality conditions and a monotone algorithm follow. Exact solutions on a small alphabet and a learned digital system over $16$-QAM are then used to examine codebook contraction, soft reception, mismatched knowledge bases, and the contribution of each term in the speaker update. We close by discussing settings in which the interaction between channel noise and interpretation should matter more than it does here.

%==================================================================

\section{System Model and Problem Formulation}
\label{sec:model}
%==================================================================

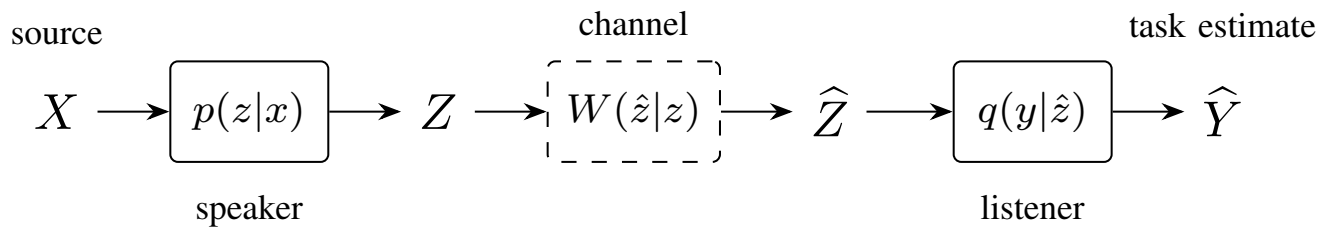
\begin{figure}[!t]
\centering
\resizebox{\columnwidth}{!}{%
\begin{tikzpicture}[
  node distance=8mm and 7mm,
  box/.style={draw,rounded corners=1.5pt,minimum height=7mm,minimum width=11mm,
              inner sep=2pt,font=\footnotesize},
  ch/.style={draw,dashed,rounded corners=1.5pt,minimum height=7mm,minimum width=12mm,
             font=\footnotesize},
  ar/.style={-{Stealth[length=1.6mm]},thin}]
\node (x) {$X$};
\node[box,right=5mm of x] (enc) {$p(z|x)$};
\node[right=5mm of enc] (z) {$Z$};
\node[ch,right=5mm of z] (w) {$W(\hat z|z)$};
\node[right=5mm of w] (zh) {$\widehat{Z}$};
\node[box,right=6mm of zh] (dec) {$q(y|\hat z)$};
\node[right=5mm of dec] (y) {$\widehat{Y}$};
\draw[ar] (x)--(enc); \draw[ar] (enc)--(z); \draw[ar] (z)--(w);
\draw[ar] (w)--(zh); \draw[ar] (zh)--(dec); \draw[ar] (dec)--(y);
\node[below=1mm of enc,font=\scriptsize] {speaker};
\node[below=1mm of dec,font=\scriptsize] {listener};
\node[above=0.5mm of w,font=\scriptsize] {channel};
\node[above=1mm of x,font=\scriptsize] {source};
\node[above=1mm of y,font=\scriptsize] {task estimate};
\end{tikzpicture}}
\caption{Noisy-channel semantics-native communication model.}
\label{fig:model}
\end{figure}

\subsection{System Model}

Consider a speaker that observes a source message $X\in\Xc$ and selects a codeword $Z\in\Zc$ according to a stochastic mapping $\Enc$. The codeword passes through a fixed channel $W(\zh|z)$, yielding an observation $\Zh\in\Zhc$ at the listener. The listener uses this observation to infer a task variable $Y\in\Yc$. The alphabets are finite, and the channel output is conditionally independent of $(X,Y)$ given $Z$. Fig.~\ref{fig:model} depicts the model.

We begin with a \emph{matched-knowledge} setting. Both agents use the same source--task distribution $p(x,y)$ and know the channel law $W$. The distribution $p(x,y)$ represents the probabilistic knowledge used for semantic inference and need not describe the complete internal knowledge of either agent. This common model makes it possible to characterize the listener exactly for a fixed speaker. Mismatched knowledge bases are treated in Proposition~\ref{prop:mismatch} and in the numerical study. We assume $p(x)>0$ for all $x$ without loss of generality.

The induced joint distribution is
\begin{equation}
  p(x,y,z,\zh)=p(x,y)\,\Enc\,W(\zh|z),
  \label{eq:joint}
\end{equation}
which satisfies the Markov chain $Y-X-Z-\Zh$. For a fixed speaker, define
\begin{align}
  p(z) &= \sum_x p(x)\Enc, \label{eq:pz}\\
  p(y|z) &= \frac{\sum_x p(x,y)\Enc}{p(z)},\quad p(z)>0, \label{eq:pyz}\\
  \pzh &= \sum_z p(z)W(\zh|z). \label{eq:pzh}
\end{align}
Conditional distributions at zero-probability events are assigned arbitrarily, since they do not affect the objective.

The listener is a conditional distribution $q(y|\zh)$, without a particular receiver architecture. The speaker is the optimization variable, and the listener is characterized as the optimal response to that speaker.

\subsection{Problem Formulation}

We optimize the speaker over the product of probability simplices
$\Delta=\{\Enc\ge 0:\sum_z\Enc=1,\ \forall x\in\Xc\}$, using
\begin{equation}
  \min_{\Enc\in\Delta}\quad
  \mathcal L[\Enc]
  =I(X;Z)-\gamma I(Z;\Zh)-\beta I(\Zh;Y),
  \label{eq:objective}
\end{equation}
where $\gamma\ge 0$ and $\beta>0$. The mutual information quantities are evaluated under~\eqref{eq:joint}. In particular, the task term is measured at the \emph{channel output} rather than at the transmitted codeword.

The term $I(X;Z)$ is an information-complexity penalty in the bottleneck sense. The term $I(\Zh;Y)$ measures task-relevant information available after transmission. The channel-information term $I(Z;\Zh)$ rewards distinguishability of codewords at the channel output. We keep it with a separate weight in order to test the reward used in prior formulations, not to advocate it. When $\gamma=0$ and the channel is noiseless,~\eqref{eq:objective} reduces to the classical tradeoff $I(X;Z)-\beta I(Z;Y)$.

\begin{remark}[Interpretation of the channel-information weight]
\label{rem:sign}
The identity
\begin{equation}
 I(X;Z)-\gamma I(Z;\Zh)
 =(1-\gamma)H(Z)-H(Z|X)+\gamma H(Z|\Zh)
 \label{eq:entropy-decomp}
\end{equation}
invites reading $\gamma=1$ as a threshold. For a noiseless channel, $H(Z|\Zh)=0$, and $\gamma=1$ indeed separates compression-favoring from entropy-favoring regimes. For a general channel, $H(Z|\Zh)$ also depends on the speaker, and no such separation holds in general. The coefficient matters instead for the algorithm. When $\gamma\le1$, both $H(Z)$ and $H(Z|\Zh)$ enter with nonnegative weights, which Proposition~\ref{prop:mono} uses to obtain a monotone algorithm.
\end{remark}

%==================================================================

\section{Optimal Receiver Structure}
\label{sec:receiver}
%==================================================================

We first express the objective through auxiliary distributions, then characterize the optimal listener and the channel-dependent distortion that enters the speaker update. All identities here hold for any fixed speaker.

\subsection{Variational Representation}
\label{sec:var}

\begin{lemma}\label{lem:comp}
For any distribution $r$ on $\Zc$ that is positive on the support of $p(z)$,
\begin{align}
\sum_{x,z}p(x)\Enc\log\frac{\Enc}{r(z)}
&=I(X;Z)+\KL{p(z)}{r(z)}\nonumber\\
&\ge I(X;Z),
\end{align}
with equality if and only if $r=p(z)$.
\end{lemma}
\begin{IEEEproof}
Insert $p(z)$ into the logarithm and separate the resulting terms. The first is $I(X;Z)$, and the second is $\sum_z p(z)\log[p(z)/r(z)]$. Nonnegativity and the equality condition follow from the properties of KL divergence.
\end{IEEEproof}

\begin{lemma}\label{lem:task}
For any conditional distribution $q(y|\zh)$ that is positive wherever $p(\zh,y)>0$,
\begin{align}
&I(\Zh;Y)-\sum_{\zh,y}p(\zh,y)\log\frac{q(y|\zh)}{p(y)}\nonumber\\
&\qquad=\sum_{\zh}\pzh\KL{p(\cdot|\zh)}{q(\cdot|\zh)}\ge0,
\end{align}
with equality precisely when $q(\cdot|\zh)=p(\cdot|\zh)$ for all $\zh$ with $\pzh>0$.
\end{lemma}
\begin{IEEEproof}
Subtract the logarithmic expressions and use $p(\zh,y)=\pzh p(y|\zh)$. The difference is the displayed weighted sum of KL divergences.
\end{IEEEproof}

\begin{definition}[Surrogate objective]
For an encoder $\Enc$, an auxiliary marginal $r(z)$, and a conditional listener $q(y|\zh)$, define
\begin{equation}
\widetilde{\mathcal L}[\Enc,r,q]
=F_1-\gamma I(Z;\Zh)+F_3,
\label{eq:surrogate}
\end{equation}
where
\begin{align}
F_1&=\sum_{x,z}p(x)\Enc\log\frac{\Enc}{r(z)},\\
F_3&=-\beta\sum_{\zh,y}p(\zh,y)\log\frac{q(y|\zh)}{p(y)}.
\end{align}
\end{definition}

\begin{proposition}[Tightness of the surrogate]
\label{prop:tight}
For every fixed encoder, $\widetilde{\mathcal L}[\Enc,r,q]\ge\mathcal L[\Enc]$, and
\begin{equation}
\mathcal L[\Enc]=\min_{r,q}\widetilde{\mathcal L}[\Enc,r,q].
\end{equation}
The minimum is attained at $r^\star(z)=p(z)$ and $q^\star(y|\zh)=p(y|\zh)$ on their respective positive-probability supports.
\end{proposition}
\begin{IEEEproof}
Lemma~\ref{lem:comp} gives $F_1\ge I(X;Z)$, and Lemma~\ref{lem:task}, together with $\beta>0$, gives $F_3\ge-\beta I(\Zh;Y)$. The channel mutual information is unchanged. Both inequalities become equalities at the stated auxiliary distributions, yielding the result.
\end{IEEEproof}

With its negative coefficient, $-\gamma I(Z;\Zh)$ taken alone admits no auxiliary minimization. It is therefore kept explicitly, and its derivative enters the speaker update. For $\gamma\le1$ it can instead be bounded jointly with the compression term, as Proposition~\ref{prop:mono} shows.

\subsection{Optimal Listener Decomposition}
\label{sec:listener}

\begin{proposition}[Optimal listener]
\label{prop:decomp}
For any encoder and every observation $\zh$ with $\pzh>0$, the minimizing listener in Proposition~\ref{prop:tight} is
\begin{equation}
q^\star(y|\zh)=\sum_z p(z|\zh)p(y|z),\qquad
p(z|\zh)=\frac{W(\zh|z)p(z)}{\pzh},
\label{eq:decomp}
\end{equation}
where $p(y|z)$ is defined in~\eqref{eq:pyz} for $p(z)>0$. Terms with $p(z|\zh)=0$ do not contribute.
\end{proposition}
\begin{IEEEproof}
From~\eqref{eq:joint}, marginalizing over $x$ yields
$p(y,z,\zh)=p(y,z)W(\zh|z)$, so $Y$ and $\Zh$ are conditionally independent given $Z$. Therefore
$p(y|\zh)=\sum_z p(z|\zh)p(y|z,\zh)=\sum_z p(z|\zh)p(y|z)$. Bayes' rule gives the stated expression for $p(z|\zh)$.
\end{IEEEproof}

The first factor in~\eqref{eq:decomp} is a channel posterior over codewords, and the second is the semantic interpretation induced by the speaker. For design, the identity means that the listener can retain channel uncertainty without a hard codeword decision, while $p(y|z)$ keeps the form it has without a channel. The interpretation term remains tied to the speaker, and a listener built for a noiseless speaker therefore stops being optimal once the speaker is redesigned for the channel. The decomposition also holds for continuous observations, with $W(\zh|z)$ replaced by a conditional density.

\subsection{Channel-Averaged Semantic Distortion}
\label{sec:instability}

With $q$ fixed, differentiating the task term of~\eqref{eq:surrogate} with respect to $p(z|x)$ gives, up to a term independent of $z$, the distortion
\begin{equation}
\Ex{W(\cdot|z)}{\KL{p(\cdot|x)}{q(\cdot|\zh)}}.
\label{eq:avgdiv}
\end{equation}
It can be expressed through a normalized geometric mean of the listener distributions reachable from $z$.

\begin{definition}[Channel-averaged listener]
\label{def:qtilde}
For each $z$, let
\begin{equation}
\tilde q_u(y|z)=\prod_{\zh:W(\zh|z)>0}
q(y|\zh)^{W(\zh|z)},\qquad
Z_q(z)=\sum_y\tilde q_u(y|z),
\end{equation}
and define $\tilde q(y|z)=\tilde q_u(y|z)/Z_q(z)$ whenever $Z_q(z)>0$.
\end{definition}

\begin{lemma}[Geometric-average identity]
\label{lem:zq}
Fix $z$ and suppose $q(y|\zh)>0$ for all $y\in\Yc$ and all $\zh$ with $W(\zh|z)>0$. Then, for any $x$,
\begin{align}
&\Ex{W(\cdot|z)}{\KL{p(\cdot|x)}{q(\cdot|\zh)}}\nonumber\\
&\qquad=\KL{p(\cdot|x)}{\tilde q(\cdot|z)}-\log Z_q(z).
\label{eq:zqfact}
\end{align}
Moreover $0<Z_q(z)\le1$, with equality $Z_q(z)=1$ if and only if $q(\cdot|\zh)$ is identical for all channel outputs with $W(\zh|z)>0$.
\end{lemma}

The decomposition in~\eqref{eq:zqfact} separates a KL distortion relative to the channel-averaged listener from a nonnegative term $-\log Z_q(z)$. We refer to the latter as \emph{interpretation instability}. It measures the disagreement among semantic distributions associated with outputs reachable from the same transmitted codeword. It is the negative logarithm of a weighted Chernoff coefficient,
\begin{equation}
-\log Z_q(z)=-\log\sum_y\prod_{\zh}q(y|\zh)^{W(\zh|z)}.
\end{equation}
Unlike in the Chernoff information, the weights are fixed by the channel law $W(\cdot|z)$.

If $W(\cdot|z)$ has only two outputs with probabilities $\lambda$ and $1-\lambda$, writing $q_i=q(\cdot|\zh_i)$ gives
\begin{equation}
-\log Z_q(z)=(1-\lambda)D_\lambda(q_1\|q_2)
=\lambda D_{1-\lambda}(q_2\|q_1),
\label{eq:renyi}
\end{equation}
where $D_a(P\|Q)=(a-1)^{-1}\log\sum_y P(y)^aQ(y)^{1-a}$ denotes the R\'enyi divergence. Interpretation instability thus measures disagreement among listener distributions, which can be small even when the transmitted codeword is uncertain.

\begin{lemma}[Local spread approximation]
\label{lem:secondorder}
Fix $z$ and define $\bar q_z(y)=\sum_{\zh}W(\zh|z)q(y|\zh)$. Assume $\bar q_z(y)>0$ for every $y$ and write
$q(y|\zh)=\bar q_z(y)(1+\epsilon_{y\zh})$ for reachable outputs, with $\epsilon=\max_{y,\zh:W(\zh|z)>0}|\epsilon_{y\zh}|<1$. For fixed finite alphabets, as $\epsilon\to0$,
\begin{equation}
-\log Z_q(z)=\frac12\Ex{W(\cdot|z)}{\chisq{q(\cdot|\zh)}{\bar q_z}}+O(\epsilon^3),
\label{eq:secondorder}
\end{equation}
where $\chisq{P}{Q}=\sum_y[P(y)-Q(y)]^2/Q(y)$. For the two-output case, the leading term is
$\frac12\lambda(1-\lambda)\sum_y[q_1(y)-q_2(y)]^2/\bar q_z(y)$.
\end{lemma}

When the reachable listener distributions are close, interpretation instability is thus second order in their relative differences, even if the posterior $p(z|\zh)$ is far from concentrated. Conversely, interpretation instability does not determine the gain of the posterior-preserving listener over hard codeword decisions. For a channel whose output is independent of its input, every $q^\star(\cdot|\zh)$ equals $p(y)$ and $Z_q(z)=1$. A hard decision $z^\ast$ instead yields $p(y|z^\ast)$, which generally differs from $p(y)$ and incurs a larger expected log-loss. The quantity $-\log Z_q(z)$ therefore belongs to the speaker update and does not measure receiver suboptimality.

\begin{example}[Equal distortion, unequal stability]
\label{ex:stability}
Let $\Yc=\{0,1\}$ and fix a listener. Codeword $z_1$ reaches outputs that are all read as $q(\cdot|\zh)=(0.5,0.5)$. Codeword $z_2$ reaches two outputs with probability $1/2$ each, read as $(0.9,0.1)$ and $(0.1,0.9)$. Both codewords have $\tilde q(\cdot|z)=(0.5,0.5)$, so $\KL{p(\cdot|x)}{\tilde q(\cdot|z)}$ is identical for every source symbol. However $Z_q(z_1)=1$ while $Z_q(z_2)=2\sqrt{0.09}=0.6$, and~\eqref{eq:zqfact} gives a channel-averaged distortion larger by $-\log0.6=0.511$ nats for $z_2$. With $\gamma=0$ and equal priors, the speaker update weights $z_2$ by $0.6^\beta$ relative to $z_1$, a factor of about $21$ at $\beta=6$, although the conventional distortion cannot tell the two codewords apart.
\end{example}

Interpretation instability can thus change the speaker's choice in principle. Whether it does depends on whether such variation occurs independently of the distortion, which the experiments examine.

%==================================================================

\section{Optimal Speaker and Alternating Solution}
\label{sec:tx}
%==================================================================

With the receiver determined, we derive the speaker's stationary conditions, show that the resulting iteration is monotone for $\gamma\le1$, and summarize the algorithm.

\subsection{Self-Consistent Equations}
\label{sec:stat}

The channel term depends on the encoder both through $p(z)$ and through the output marginal $\pzh$ it induces.

\begin{lemma}\label{lem:dchan}
With $p(z)$ and $\pzh$ as in~\eqref{eq:pz} and~\eqref{eq:pzh},
\begin{equation}
  \frac{\partial I(Z;\Zh)}{\partial p(z)} = \KL{W(\cdot|z)}{\pzh} - 1,
\end{equation}
and consequently
\begin{align}
\frac{\partial I(Z;\Zh)}{\partial \Enc} = p(x)[\KL{W(\cdot|z)}{\pzh}-1].
\end{align}
\end{lemma}

\begin{theorem}[Self-consistent equations]
\label{thm:main}
Let $(\Enc,r,q)$ be a stationary point of $\widetilde{\mathcal{L}}$ with $\Enc>0$ everywhere, where $\pzh$ is understood as the induced marginal~\eqref{eq:pzh} and is differentiated accordingly. Then
\begin{align}
  r(z) &= p(z), \label{eq:r}\\
  q(y|\zh) &= p(y|\zh) = \sum_z p(z|\zh)p(y|z), \label{eq:q}\\
  \Enc &\propto p(z)\,
   e^{\,\gamma\KL{W(\cdot|z)}{\pzh}
   \;-\; \beta\Ex{W(\cdot|z)}{\KL{p(\cdot|x)}{q(\cdot|\zh)}}},
   \label{eq:enc}
\end{align}
with the constant of proportionality fixed by $\sum_z\Enc=1$. Equivalently, by Lemma~\ref{lem:zq},
\begin{align}
  \Enc \propto p(z)\,
  &e^{\,\gamma\KL{W(\cdot|z)}{\pzh}+\beta\log Z_q(z)}\nonumber\\
  &\times e^{-\beta\KL{p(\cdot|x)}{\tilde q(\cdot|z)}}.
  \label{eq:enc2}
\end{align}
\end{theorem}

\begin{remark}[Why the surrogate suffices]
\label{rem:envelope}
Although~\eqref{eq:enc} is derived with $r$ and $q$ held fixed, it characterizes the stationary points of $\mathcal L$ itself. By Proposition~\ref{prop:tight}, $\mathcal L=\min_{r,q}\widetilde{\mathcal L}$. On the relative interior of a fixed support where the relevant posteriors are positive, the auxiliary minimizers are unique, and the envelope identity gives $\nabla\mathcal L=\nabla\widetilde{\mathcal L}|_{(r^\star,q^\star)}$, since the terms involving $\partial r^\star/\partial\Enc$ and $\partial q^\star/\partial\Enc$ vanish at the inner optimum. Lemma~\ref{lem:dchan} separately accounts for the dependence of $I(Z;\Zh)$ on the output marginal. At boundary points, stationarity is interpreted through feasible directional derivatives and the KKT conditions.
\end{remark}

The update~\eqref{eq:enc2} reweights the prior $p(z)$, which carries the compression pressure of the bottleneck, by three factors. The factor $\gamma\KL{W(\cdot|z)}{\pzh}$ rewards codewords whose output distribution is far from the average output, as in the Blahut--Arimoto algorithm for capacity~\cite{blahut1972,arimoto1972}. The factor $\beta\log Z_q(z)$ penalizes codewords whose interpretation is unstable across channel realizations. The last factor is the bottleneck distortion, measured against the channel-averaged listener. Setting $\gamma=0$ removes only the first of these.

\begin{corollary}[Reduction to the information bottleneck]
\label{cor:ib}
Let $\gamma=0$ and suppose the channel output identifies the codeword, $H(Z|\Zh)=0$. Equivalently, the output sets $\{\zh:W(\zh|z)>0\}$ are disjoint across codewords in the support of $p(z)$, and the noiseless channel $W(\zh|z)=\delta_{z\zh}$ is a special case. Then~\eqref{eq:enc2} becomes
\begin{equation}
  \Enc \propto p(z)\,e^{-\beta\KL{p(\cdot|x)}{p(\cdot|z)}},
\end{equation}
the self-consistent equation of the information bottleneck~\cite{tishby1999}. Setting $\gamma=0$ alone does not suffice, since the distortion is then measured against $\tilde q(\cdot|z)$ rather than $p(\cdot|z)$, and $\log Z_q(z)<0$ whenever two outputs reachable from $z$ lead to different posteriors. A codeword-identifying channel alone does not suffice either. With $\gamma>0$, the update becomes $\Enc\propto p(z)^{1-\gamma}e^{-\beta\KL{p(\cdot|x)}{p(\cdot|z)}}$.
\end{corollary}

\begin{IEEEproof}
With disjoint output sets, $p(z|\zh)=1$ for the unique codeword reaching $\zh$. Proposition~\ref{prop:decomp} then gives $q(y|\zh)=p(y|z)$ for every $\zh$ reachable from $z$, and Definition~\ref{def:qtilde} gives $\tilde q_u(y|z)=p(y|z)$, hence $Z_q(z)=1$. The $\gamma$ term vanishes by assumption. The claim for $\gamma=0$ alone is the equality condition of Lemma~\ref{lem:zq}. For $\gamma>0$, $\pzh=p(z)W(\zh|z)$ on the outputs reachable from $z$, so $\KL{W(\cdot|z)}{\pzh}=-\log p(z)$.
\end{IEEEproof}

\subsection{Monotone Updates and Damping}
\label{sec:curv}

The self-consistent equations do not by themselves establish optimality or convergence. The answer depends on whether $\gamma$ exceeds one.

\begin{proposition}[Structure of the objective]
\label{prop:dc}
For fixed $p(x,y)$ and $W$, $I(X;Z)$ and $I(\Zh;Y)$ are convex in $\Enc$ and $I(Z;\Zh)$ is concave, so $\mathcal L$ is a difference of convex functions. Moreover,
$-\gamma\log\min\{|\Zc|,|\Zhc|\}-\beta H(Y)\le\mathcal L[\Enc]\le\log\min\{|\Xc|,|\Zc|\}$.
\end{proposition}
\begin{IEEEproof}
$I(X;Z)$ is convex in $p(z|x)$. The joint $p(\zh,y)$ and the product $p(\zh)p(y)$ are affine in $\Enc$, so joint convexity of relative entropy gives convexity of $I(\Zh;Y)$. $I(Z;\Zh)$ is concave in the input distribution $p(z)$, which is affine in $\Enc$. The bounds follow from $0\le I(A;B)\le\min\{H(A),H(B)\}$.
\end{IEEEproof}

By~\eqref{eq:entropy-decomp}, $\mathcal L=-H(Z|X)+(1-\gamma)H(Z)+\gamma H(Z|\Zh)-\beta I(\Zh;Y)$. For $\gamma\le1$, both entropies enter with nonnegative weights and are minima of cross-entropies, which yields a joint upper bound.

\begin{proposition}[Monotone updates for $\gamma\le1$]
\label{prop:mono}
Let $0\le\gamma\le1$. For an encoder $\Enc$, a distribution $r$ on $\Zc$, a conditional distribution $\phi(z|\zh)$, and a listener $q(y|\zh)$, define
\begin{align}
J[\Enc,r,\phi,q]
&=\sum_{x,z}p(x)\Enc\log\Enc\nonumber\\
&\quad-(1-\gamma)\sum_z p(z)\log r(z)\nonumber\\
&\quad-\gamma\sum_{z,\zh}p(z)W(\zh|z)\log\phi(z|\zh)+F_3.
\label{eq:jointsur}
\end{align}
Then the following hold.
\begin{enumerate}
\item[(i)] $J[\Enc,r,\phi,q]\ge\mathcal L[\Enc]$, with equality at $r=p(z)$, $\phi=p(z|\zh)$ and $q=p(y|\zh)$.
\item[(ii)] Let $p^k$ be an interior encoder, and fix $(r,\phi,q)$ at their equality values under $p^k$. The unique minimizer of $J$ over $\Delta$ is the update $p^{\mathrm{BA}}$ given by~\eqref{eq:enc} under $p^k$. Moreover, $\mathcal L[p^{k+1}]\le\mathcal L[p^k]$ for every geometric interpolation step~\eqref{eq:damp}, defined in Remark~\ref{rem:damp} below, with $0<\eta\le1$, and the inequality is strict unless $p^{\mathrm{BA}}=p^k$.
\item[(iii)] For the undamped iteration $p^{k+1}=p^{\mathrm{BA}}$, the objective values converge, and every accumulation point in the interior of $\Delta$ satisfies~\eqref{eq:enc}.
\end{enumerate}
\end{proposition}

The role of $\gamma=1$ is therefore algorithmic. Below it, the Blahut--Arimoto update is a block coordinate descent on $J$.

\begin{remark}[Damping for $\gamma>1$]
\label{rem:damp}
For $\gamma>1$, the coefficient of $H(Z)$ in~\eqref{eq:jointsur} is negative and $J$ no longer bounds the objective. Since $-\gamma I(Z;\Zh)$ is convex, it cannot be majorized alone by linearization, and a full step is not guaranteed to descend. We then use the geometric interpolation
\begin{equation}
 p^{k+1}(z|x)\propto [p^k(z|x)]^{1-\eta}
 [p^{\mathrm{BA}}(z|x)]^\eta,
 \qquad 0<\eta\le1,
 \label{eq:damp}
\end{equation}
and accept a candidate only when the objective decreases. The derivative of $\mathcal L$ along this path at $\eta=0$ is strictly negative at a nonstationary interior point, so a sufficiently small step is always accepted in exact arithmetic. Each accepted step therefore decreases the objective.
\end{remark}

For $\gamma>1$, the objective values of accepted iterates still converge by Proposition~\ref{prop:dc}.

\subsection{Algorithm and Complexity}
\label{sec:algo}

Theorem~\ref{thm:main} gives Algorithm~\ref{alg:cbba}. The encoder is the only state variable, and all other quantities follow through
\begin{equation}
  \Enc \to p(z) \to p(y|z) \to \pzh \to p(z|\zh) \to q \to \tilde q, Z_q .
\end{equation}

\begin{algorithm}[t]
\caption{Channel-aware speaker iteration with backtracking}
\label{alg:cbba}
\begin{algorithmic}[1]
\Require $p(x,y)$, $W$, $\gamma,\beta$, $\eta_0$, $\eta_{\min}$, tolerance $\epsilon$
\State Initialize a strictly positive $p^0(z|x)$ and evaluate $\mathcal L^0$
\For{$k=0,1,\ldots$}
  \State Compute $p^k(z)$, $p^k(\zh)$, $p^k(y|z)$ and $p^k(z|\zh)$
  \State Set $q^k(y|\zh)=\sum_zp^k(z|\zh)p^k(y|z)$
  \State Compute $\tilde q^k$, $Z_q^k$ and $\KL{W(\cdot|z)}{p^k(\zh)}$
  \State Form $p^{\mathrm{BA}}(z|x)$ from~\eqref{eq:enc2}
  \State Set $\eta\gets\eta_0$ and $\mathrm{accepted}\gets\mathrm{false}$
  \While{$\eta\ge\eta_{\min}$}
    \State Form $p^{\mathrm{trial}}$ by~\eqref{eq:damp} using $\eta$
    \If{$\mathcal L[p^{\mathrm{trial}}]<\mathcal L[p^k]$}
      \State $p^{k+1}\gets p^{\mathrm{trial}}$; $\mathrm{accepted}\gets\mathrm{true}$
      \State \textbf{break}
    \EndIf
    \State $\eta\gets\eta/2$
  \EndWhile
  \If{$\mathrm{accepted}=\mathrm{false}$}
    \State \textbf{stop} \Comment{No accepted step at the prescribed floor}
  \EndIf
  \If{$|\mathcal L[p^{k+1}]-\mathcal L[p^k]|<\epsilon$}
    \State \textbf{stop} \Comment{Numerical tolerance}
  \EndIf
\EndFor
\end{algorithmic}
\end{algorithm}

For $\gamma\le1$, Proposition~\ref{prop:mono} guarantees that the first trial with $\eta_0=1$ is accepted at every nonstationary iterate, so the backtracking loop never runs. Each iteration costs $O(n_xn_yn_z+n_zn_{\zh}n_y)$ with $n_x=|\Xc|$, $n_y=|\Yc|$, $n_z=|\Zc|$ and $n_{\zh}=|\Zhc|$, times the number of backtracking trials. When annealing in $\beta$, warm starts must be perturbed a few percent toward uniform. Otherwise a codeword driven to zero probability can never return, because~\eqref{eq:enc2} is multiplicative in $p(z)$.

\subsection{Contextual Reasoning under a Channel}
\label{sec:selfsnc}

Algorithm~\ref{alg:cbba} retains the contextual-reasoning interpretation of SNC~\cite{seo2023snc}. The listener step~\eqref{eq:q} needs $p(z)$ and $p(y|z)$, which the listener builds from the knowledge base and its belief about the speaker. In effect, the listener runs a virtual speaker. Symmetrically, the speaker step~\eqref{eq:enc2} needs $\tilde q(\cdot|z)$, which the speaker builds from the knowledge base and its picture of the listener, and thus runs a virtual listener. Neither step needs the other agent's parameters, and no gradient crosses the link.

So far both agents hold the same knowledge base, which is a stronger assumption than SNC makes and is what makes the listener a determined quantity. Once the knowledge bases differ, the listener becomes a real choice, made by an agent that works from its own model. Let the listener hold $p_L(x,y)$, an approximation of the true law $p(x,y)$ against which performance is measured. To isolate the effect of the knowledge base, we assume that the listener knows the encoder in use. Subscripts below indicate which joint law is meant.

\begin{proposition}[Cost of context mismatch]
\label{prop:mismatch}
Fix an encoder $\Enc$ and let $q_L(y|\zh)=\sum_z p_L(z|\zh)p_L(y|z)$ be the listener that Proposition~\ref{prop:decomp} produces from $p_L$ rather than from $p$. Then the excess task risk relative to the true posterior obeys
\begin{align}
  &\Ex{p}{-\log q_L(Y|\Zh)} - H(Y|\Zh)\nonumber\\
  &\quad= \sum_{\zh} \pzh\,\KL{p(\cdot|\zh)}{q_L(\cdot|\zh)}
  \label{eq:excess}\\
  &\quad\le \KL{p(x,y)}{p_L(x,y)}.
  \label{eq:mismatch}
\end{align}
\end{proposition}

The right-hand side of~\eqref{eq:mismatch} depends on neither the encoder nor the channel. It bounds the excess risk uniformly, but it ignores the data processing loss through the channel, which can only reduce the left-hand side. The proposition also concerns a fixed encoder. A speaker that redesigns its encoder against the mismatched listener is examined numerically below.

%==================================================================

%==================================================================
\section{Numerical Results}
\label{sec:num}

We evaluate the formulation in three studies. The first evaluates the objective exactly on a small alphabet, without a variational bound, so that the solution can be inspected. The second uses real data with a parametric speaker over $16$-QAM and asks what the receiver structure of Proposition~\ref{prop:decomp} is worth in practice. The third asks what the two extra terms in the speaker update contribute.

\subsection{Exact Solutions on Finite Alphabets}
\label{sec:exact}

\emph{Setup.} The source has $|\Xc|=48$ symbols in four latent classes with $|\Yc|=4$, $p(x)$ uniform, and $p(y|x)$ peaked on the class of $x$ with probability $0.75$ and a multiplicative jitter drawn once so that symbols inside a class differ. With the jitter drawn here, $I(X;Y)=0.518$ nats. We take $|\Zc|=|\Zhc|=16$ with codewords on a one-dimensional constellation $s_z\in[-1,1]$ and a discretized Gaussian kernel $W(\zh|z)\propto\exp(-(s_{\zh}-s_z)^2/2\sigma^2)$, so $\sigma$ acts as an inverse SNR. Unless stated otherwise $\gamma=0.3$ and $\eta=0.25$, so Proposition~\ref{prop:mono} guarantees descent. The solver covers $38$ values of $\beta$ from $0.5$ to $12$, including $\beta=6$. At each value it keeps the best of forward and backward warm-started anneals with six random restarts, and then re-seeds each $\beta$ from its neighbors until no objective improves. This bidirectional re-trace avoids the suboptimal branches that a single anneal can follow near phase transitions. Warm starts are perturbed three percent toward uniform.

\begin{figure}[t]
\centering
\includegraphics[width=\columnwidth]{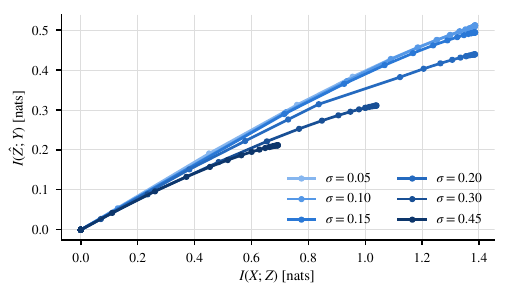}
\caption{Compression against task relevance obtained by annealing $\beta$ for six channel widths.}
\label{fig:plane}
\end{figure}

\begin{figure}[t]
\centering
\includegraphics[width=\columnwidth]{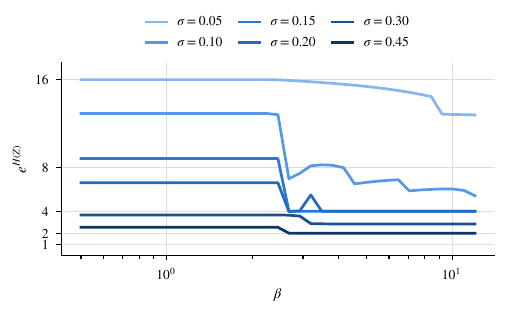}
\caption{Effective codebook size against $\beta$. Below the first transition, the marginal follows the input favored by the channel-information term.}
\label{fig:contract}
\end{figure}

\emph{Codebook contraction.} Fig.~\ref{fig:plane} shows the pairs $(I(X;Z),I(\Zh;Y))$. On the cleanest channel the curve reaches $0.511$ nats at $I(X;Z)=1.39$, close to $I(X;Y)$. As $\sigma$ grows the curve drops and stops short, since beyond a noise-dependent point extra representational content cannot be delivered. Table~\ref{tab:beta6} reports the operating point at $\beta=6$. The perplexity $e^{H(Z)}$ of the codeword marginal falls from $15.1$ at $\sigma=0.05$ to $2.0$ at $\sigma=0.45$, although all $16$ codewords remain available. Since unused codewords carry negligible probability, these solutions lie on the boundary of $\Delta$ in practice, where the KKT conditions of Remark~\ref{rem:envelope} apply. Fig.~\ref{fig:contract} shows that the contraction proceeds through plateaus, most visibly at $4$ and $2$, separated by narrow ranges of $\beta$. This is the signature of the bottleneck phase transitions of~\cite{wu2020learnability}, now driven by the channel, and the plateau at large $\beta$ is set by $\sigma$ rather than by $|\Zc|$.

\begin{figure}[t]
\centering
\includegraphics[width=\columnwidth]{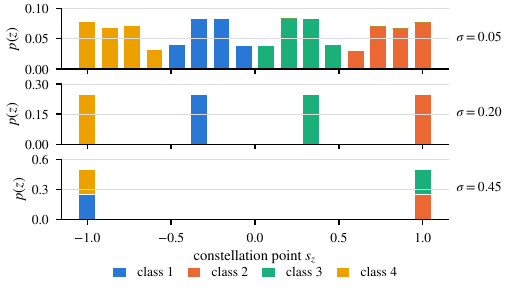}
\caption{Codeword usage $p(z)$ at $\beta=6$, colored by the latent class each codeword serves.}
\label{fig:assign}
\end{figure}

\emph{Codeword arrangement.} Fig.~\ref{fig:assign} shows which latent class each codeword serves at $\beta=6$. On the cleanest channel every class occupies a contiguous block of four neighboring points, and the points at the boundaries between blocks are used least. The errors such a channel makes, confusions between neighbors, therefore rarely change the class. At $\sigma=0.20$ each class keeps a single point and the four points are spread as far apart as the constellation allows. At $\sigma=0.45$ only the two end points survive, and the classes are merged in pairs that were adjacent in the previous arrangements. None of these arrangements is imposed in the objective. They arise because the task term is evaluated on $\Zh$, which makes a confusion between two codewords costly only when the two carry different classes.

\begin{table}[t]
\centering
\caption{Operating point at $\beta=6$. IB is the classical bottleneck designed for $W=I$ and evaluated under the true channel. The $0.002$-nat gap between the two cleanest channels is within the restart spread.}
\label{tab:beta6}
\small
\begin{tabular}{@{}lccccc@{}}
\toprule
$\sigma$ & $I(X;Z)$ & $I(Z;\Zh)$ & $I(\Zh;Y)$ & $e^{H(Z)}$ & $I(\Zh;Y)$ IB\\
\midrule
0.05 & 1.376 & 2.492 & 0.505 & 15.1 & 0.454\\
0.10 & 1.376 & 1.573 & 0.507 & 6.8  & 0.193\\
0.15 & 1.374 & 1.326 & 0.492 & 4.0  & 0.120\\
0.20 & 1.357 & 1.173 & 0.435 & 4.0  & 0.078\\
0.30 & 1.002 & 0.856 & 0.306 & 2.8  & 0.035\\
0.45 & 0.665 & 0.629 & 0.208 & 2.0  & 0.015\\
\bottomrule
\end{tabular}
\end{table}

\emph{Comparison with the bottleneck.} The reference is the classical bottleneck, obtained from~\eqref{eq:objective} with $W$ replaced by the identity and $\gamma=0$ (Corollary~\ref{cor:ib}) and evaluated under the true channel with the optimal listener of Proposition~\ref{prop:decomp}. It uses $14.1$ effective codewords at every noise level. The channel-aware design delivers $0.507$ against $0.193$ nats at $\sigma=0.10$ and $0.306$ against $0.035$ at $\sigma=0.30$, a ratio that rises from $2.6$ to $14$ over $\sigma\in[0.10,0.45]$ and is $1.11$ on the cleanest channel. A noiseless design with $\gamma=0.3$, which follows $p(z)^{0.7}$ by Corollary~\ref{cor:ib}, is slightly stronger under noise ($0.202$ nats at $\sigma=0.10$), and the ratio against it still rises from $2.5$ to $4.9$. The bottleneck measures relevance on $Z$ and has no reason to leave codewords unused, whereas our objective measures it on $\Zh$ and gives up resolution to buy separation. With both encoders decoded by the same optimal receiver, the entire gap is due to the speaker.

\emph{Convergence.} At $\sigma=0.20$ and $\beta=6$ from a common random start, every $\eta\in\{0.1,0.25,0.5,1\}$ converges without an ascent step, as Proposition~\ref{prop:mono} guarantees. Damping affects only the fixed point. The undamped iteration reaches $\mathcal L=-1.426$ with $2.8$ effective codewords and every damped run reaches $-1.598$ with $4.0$, since aggressive updates commit early to a codeword assignment.
\emph{Larger channel-information weights.} Over $20$ random starts at $\sigma=0.20$ and $\beta=6$, the undamped iteration shows no ascent step up to $\gamma=1.5$, so $\gamma\le1$ is sufficient but not necessary. At $\gamma=5$ every undamped run oscillates and ends at a mean objective of $-0.01$, whereas the backtracking rule of Algorithm~\ref{alg:cbba} reaches $-7.11$ from the same starts and rarely rejects a full step.

\subsection{A Digital System over 16-QAM}
\label{sec:vq}

\emph{Architecture.} The speaker is a two-hidden-layer network mapping the source to $k$ distributions $p_\theta(z_i|x)$ over an $M$-point constellation. One point $s_{z_i}$ of unit average power is sent per channel use over AWGN with variance $\sigma_n^2$, so $\mathrm{SNR}=10\log_{10}(1/\sigma_n^2)$~dB. The receiver follows~\eqref{eq:decomp} in its continuous-output form. Its first stage is the exact per-use posterior
\begin{equation}
  p(z_i|r_i) \;\propto\; p(z_i)\,\exp\!\big(-|r_i - s_{z_i}|^2/\sigma_n^2\big),
  \label{eq:eq-awgn}
\end{equation}
where $r_i$ is the received sample. The joint posterior over $(z_1,\dots,z_k)$ is not the product of these marginals, but they are sufficient for it, since each determines $W(r_i|\cdot)$ up to scale. The second stage is a network $q_\phi(y|\cdot)$ on the concatenated posteriors, and nothing inside it depends on the channel. Training minimizes
\begin{equation}
  \mathcal{L}_{\mathrm{var}}
  = \mathbb{E}\big[-\log q_\phi(y|\cdot)\big]
  + \frac{\lambda}{k}\sum_i \mathbb{E}_x\big[\KL{p_\theta(z_i|x)}{p(z_i)}\big],
\end{equation}
the variational form of~\eqref{eq:objective} with $\gamma=0$, where $p(z_i)$ is the batch codeword marginal. The channel remains present through~\eqref{eq:eq-awgn}. Sampling uses the straight-through Gumbel-softmax estimator~\cite{jang2017}. At high SNR the posterior saturates and its gradient vanishes, so the interpreter receives $\pi+(\pi_\theta-\mathrm{sg}[\pi_\theta])$, where $\pi$ is~\eqref{eq:eq-awgn}, $\pi_\theta=p_\theta(z_i|x)$ and $\mathrm{sg}$ stops gradients. The forward value is the true posterior, while the speaker receives gradient directly rather than through the saturated equalizer. Without this path the speaker fails to train from $6$~dB upward. The same path is used for both receivers compared below and cannot favor either.

\emph{Setup.} The source is the $8\times8$ digit set of scikit-learn~\cite{pedregosa2011}, $1797$ samples in ten classes, split $70/30$. We use $k=8$, $M=16$, hidden width $256$, $\lambda=0.15$, Gumbel temperature $1$, batch size $128$, and $150$ epochs of Adam with learning rate $10^{-3}$ and cosine decay. At test time codewords are sampled, the equalizer uses the training marginal, and accuracy is averaged over $20$ noise realizations. Each configuration is trained with five seeds. The channel-oblivious reference is trained at $30$~dB and deployed with the matching equalizer.

\begin{table}[t]
\centering
\caption{Digit classification over $16$-QAM over five seeds. Gain is soft minus hard.}
\label{tab:vq}
\footnotesize\setlength{\tabcolsep}{2.5pt}
\begin{tabular}{@{}lcccc@{}}
\toprule
SNR & soft & hard & gain & oblivious\\
{}[dB] & posterior & demod. & [pp] & speaker\\
\midrule
$-6$ & $0.386\pm0.096$ & $0.342\pm0.074$ & $+4.4\pm4.0$ & $0.216\pm0.087$\\
$-3$ & $0.739\pm0.081$ & $0.576\pm0.037$ & $+16.3\pm2.6$ & $0.367\pm0.104$\\
$0$ & $0.910\pm0.016$ & $0.761\pm0.076$ & $+14.9\pm3.2$ & $0.571\pm0.107$\\
$3$ & $0.943\pm0.004$ & $0.924\pm0.017$ & $+1.9\pm0.6$ & $0.759\pm0.083$\\
$6$ & $0.952\pm0.002$ & $0.948\pm0.004$ & $+0.4\pm0.2$ & $0.878\pm0.038$\\
$9$ & $0.955\pm0.004$ & $0.952\pm0.003$ & $+0.3\pm0.2$ & $0.929\pm0.012$\\
$12$ & $0.953\pm0.003$ & $0.953\pm0.003$ & $0.0\pm0.2$ & $0.948\pm0.005$\\
$18$ & $0.953\pm0.004$ & $0.953\pm0.004$ & $0.0\pm0.1$ & $0.953\pm0.003$\\
\bottomrule
\end{tabular}
\end{table}

\begin{figure}[t]
\centering
\includegraphics[width=\columnwidth]{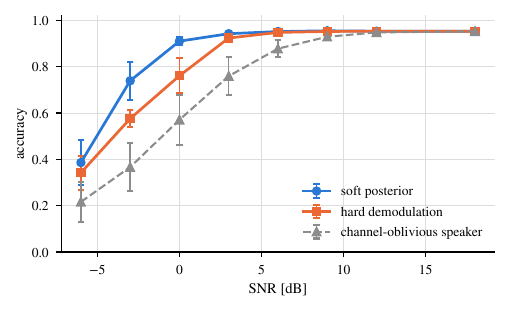}
\caption{Soft posterior against hard demodulation, with the channel-oblivious speaker for reference.}
\label{fig:softhard}
\end{figure}

\begin{figure}[t]
\centering
\includegraphics[width=\columnwidth]{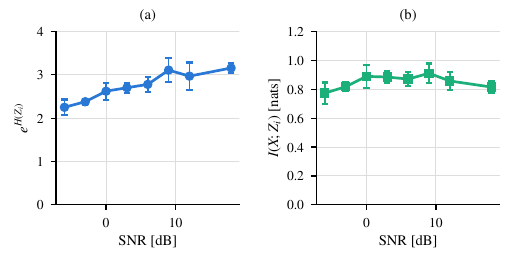}
\caption{Codebook contraction in the digital system over five seeds. (a) Effective codebook size. (b) Per-use rate $I(X;Z_i)$.}
\label{fig:contractd}
\end{figure}

\emph{Channel-aware and channel-oblivious speakers.} At $0$~dB the channel-aware speaker reaches $91.0\%$ against $57.1\%$ for the oblivious speaker, and $73.9\%$ against $36.7\%$ at $-3$~dB (Table~\ref{tab:vq} and Fig.~\ref{fig:softhard}), with the same channel uses, constellation and correct equalizer. The two converge by $12$~dB. Since $\gamma=0$, none of the gap comes from the channel-information term. The mechanism is the contraction of the exact study (Fig.~\ref{fig:contractd}). The effective codebook falls from $3.2\pm0.1$ points at $18$~dB to $2.2\pm0.2$ at $-6$~dB out of $M=16$, while $I(X;Z)$ stays between $0.77$ and $0.91$ nats per channel use. At low SNR the speaker thus maps each source almost deterministically onto fewer, better separated points, a repetition-like behavior. The contraction is narrower than in the exact study because $\lambda$ already keeps the codebook small at high SNR. Its agreement with the exact study, here without the channel-information term, suggests that it comes from the task term measured on $\Zh$.

\emph{Soft and hard reception.} Digital task-oriented designs generally demodulate to one constellation index before inference~\cite{xie2023rib}. The hard receiver differs from the soft one in a single line, passing $\mathbf{1}\{z=\arg\max_{z'}p(z'|r)\}$ instead of~\eqref{eq:eq-awgn}, which for a uniform prior is minimum-distance demodulation. Each is trained end to end with its own receiver, which removes any deployment mismatch from the comparison. The soft receiver gains $16.3\pm2.6$ points at $-3$~dB and $14.9\pm3.2$ at $0$~dB, then $1.9$, $0.4$ and $0.3$ points at $3$, $6$ and $9$~dB, and nothing at $12$ and $18$~dB. At $-6$~dB the difference of $4.4\pm4.0$ points is not significant. For a task-oriented objective, Proposition~\ref{prop:decomp} identifies the loss behind this soft-decision gain. A hard receiver interpreting $z^\ast(\zh)$ through $p(y|z^\ast)$ replaces the mixture~\eqref{eq:decomp} by one of its components and has excess log-loss $\sum_{\zh}\pzh\KL{q^\star(\cdot|\zh)}{p(\cdot|z^\ast(\zh))}$ by Lemma~\ref{lem:task}. It vanishes when the posterior is one-hot or when the codewords it covers share one interpretation, which is why the gain disappears at high SNR. Since our hard receiver learns its own interpreter, the expression is a guide to the idealized comparison and only approximates the measured gap. The loss also differs from $-\log Z_q(z)$, which can vanish while the soft gain is large, as the uninformative-channel example of the receiver analysis shows.

\emph{Role of the straight-through path.} Since the extra path reaches the speaker without crossing the channel, we checked that channel awareness does not come from it. Over three seeds, removing the path changes little at $-3$~dB ($0.713$ against $0.717$) but fails from $6$~dB upward, where the posterior saturates. An unbiased score-function speaker, which receives no gradient through the link, outperforms the oblivious speaker at $0$ and $6$~dB ($0.832$ against $0.635$ and $0.939$ against $0.904$) and also contracts its codebook. The speaker thus learns its channel awareness from the task loss after the channel, and the path only keeps the gradient from vanishing at high SNR.

\begin{table}[t]
\centering
\caption{Digit classification over $16$-QAM with i.i.d.\ Rayleigh fading and known CSI, five seeds. AWGN-trained is a speaker trained over AWGN at the same SNR for the same number of epochs. Standard deviations of the last two columns are at most $0.047$.}
\label{tab:fading}
\footnotesize\setlength{\tabcolsep}{2.5pt}
\begin{tabular}{@{}lccccc@{}}
\toprule
SNR & soft & hard & gain & AWGN- & oblivious\\
{}[dB] & posterior & demod. & [pp] & trained & speaker\\
\midrule
$-3$ & $0.667\pm0.068$ & $0.460\pm0.053$ & $+20.7\pm4.6$ & $0.713$ & $0.307$\\
$0$ & $0.868\pm0.017$ & $0.694\pm0.056$ & $+17.5\pm6.3$ & $0.850$ & $0.473$\\
$3$ & $0.936\pm0.006$ & $0.836\pm0.017$ & $+10.0\pm1.5$ & $0.922$ & $0.651$\\
$6$ & $0.953\pm0.008$ & $0.922\pm0.003$ & $+3.2\pm0.6$ & $0.929$ & $0.789$\\
$9$ & $0.962\pm0.002$ & $0.947\pm0.005$ & $+1.5\pm0.5$ & $0.939$ & $0.881$\\
$12$ & $0.962\pm0.005$ & $0.957\pm0.004$ & $+0.5\pm0.3$ & $0.942$ & $0.923$\\
$18$ & $0.963\pm0.003$ & $0.957\pm0.001$ & $+0.6\pm0.4$ & $0.947$ & $0.946$\\
$24$ & $0.959\pm0.003$ & $0.958\pm0.003$ & $+0.1\pm0.2$ & $0.956$ & $0.952$\\
\bottomrule
\end{tabular}
\end{table}

\emph{Rayleigh fading.} This experiment uses an independent reimplementation of the system, which agrees with Table~\ref{tab:vq} within the reported seed-to-seed spread. With Rayleigh fading, $h_i\sim\mathcal{CN}(0,1)$ independent across channel uses and known at the receiver, the first stage becomes $p(z_i|r_i,h_i)\propto p(z_i)\exp(-|r_i-h_is_{z_i}|^2/\sigma_n^2)$, and nothing else changes. In Table~\ref{tab:fading}, the soft receiver gains $20.7\pm4.6$ points at $-3$~dB, and the gain remains significant up to $6$~dB, where it is $3.2\pm0.6$ points against $0.4$ over AWGN. Deep fades lower the instantaneous SNR and keep the posterior informative over a wider range of average SNR. The effective codebook again contracts, from $3.3$ points at $24$~dB to $2.7$ at $-3$~dB. Since training from scratch under fading is unstable at low SNR, the speaker is trained for $150$ epochs over AWGN and then for $150$ epochs under fading. A speaker trained for all $300$ epochs over AWGN is $1.4$ to $2.5$ points less accurate from $3$ to $18$~dB but $4.6\pm3.6$ points more accurate at $-3$~dB, plausibly because fading makes the low-SNR training gradient noisy.

\subsection{Heterogeneous Knowledge Bases}
\label{sec:mismatchexp}
\begin{figure}[t]
\centering
\includegraphics[width=\columnwidth]{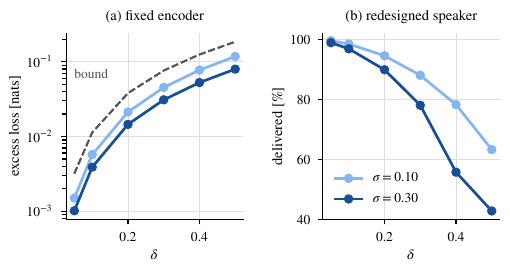}
\caption{Heterogeneous knowledge bases at $\beta=6$. (a) Excess log-loss for a fixed encoder against the bound of Proposition~\ref{prop:mismatch}. (b) Delivered task information with a redesigned speaker.}
\label{fig:mismatch}
\end{figure}

We test Proposition~\ref{prop:mismatch} on the exact problem at $\beta=6$ by handing the listener $p_L=(1-\delta)p+\delta u$, with $u$ drawn once from a flat Dirichlet over the joint alphabet and $\delta\in[0.05,0.5]$. For a fixed encoder, Fig.~\ref{fig:mismatch}(a) shows that the bound~\eqref{eq:mismatch} holds everywhere and is loose by a factor of $1.6$ to $2.1$ at $\sigma=0.10$ and $2.3$ to $3.1$ at $\sigma=0.30$, the slack growing with noise because the bound discards the data processing step through the channel. In Fig.~\ref{fig:mismatch}(b) the speaker redesigns its encoder against the mismatched listener, and the delivered task information is reported as a fraction of the matched value. At $\sigma=0.10$ it stays at $98.4\%$, $94.5\%$ and $78.2\%$ for $\delta=0.1$, $0.2$ and $0.4$, against $96.8\%$, $89.9\%$ and $55.7\%$ at $\sigma=0.30$. The loss accelerates with $\delta$ and is about twice as large on the worse channel, plausibly because a noisier channel leaves less margin for a listener that misreads the codebook.

\subsection{What the Two Extra Terms Contribute}
\label{sec:coupling}

Relative to the bottleneck, the update~\eqref{eq:enc2} adds the distinguishability reward $\gamma\KL{W(\cdot|z)}{\pzh}$ and the stability term $\beta\log Z_q(z)$. We use the exact solver throughout.

\begin{figure}[t]
\centering
\includegraphics[width=\columnwidth]{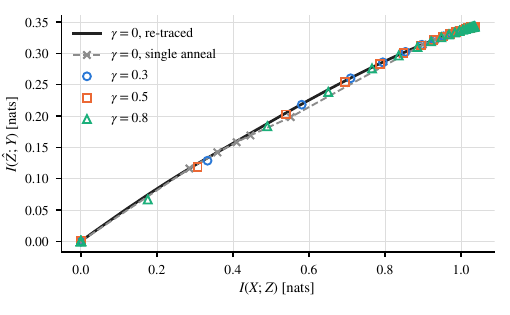}
\caption{Task--rate frontier at $\sigma=0.25$. Solid is the re-traced $\gamma=0$ curve, and dashed is a single forward anneal.}
\label{fig:frontier}
\end{figure}

\emph{Channel-information term.} Comparing encoders at a fixed $\beta$ is misleading, since codeword relabeling inflates distances between encoders with identical information quantities and a coarse $\beta$ grid can step over phase transitions. Near the transition at $\sigma=0.25$, a single forward anneal at $\beta$ intervals of $0.25$ can follow a suboptimal branch, on which $\gamma=0.3$ appears to deliver $0.218$ nats at $\beta=3.0$ against $0.142$ for $\gamma=0$. At $\beta=3.5$ this anneal stops at $(0.446,0.169)$ with objective $-0.145$, whereas the re-traced solution at $\beta$ intervals of $0.1$ reaches $(0.798,0.287)$ with $-0.206$. Against the re-traced curve, every solution for $\gamma\in\{0.3,0.5,0.8\}$ lies on or below it (Fig.~\ref{fig:frontier}), and none attains a lower $\gamma=0$ objective at the same $\beta$. Across three source draws and $\sigma\in\{0.15,0.25,0.35\}$, matched-$\beta$ differences range from $+0.068$ to $-0.160$ nats, every gain for $\gamma=0.3$ costs at least $0.034$ nats more compression, and no point lies above the $\gamma=0$ curve. Both objectives range over the same encoders. Hence $\gamma$ cannot enlarge the achievable set and only changes which point the solver reaches. With a single anneal it can reach points that the $\gamma=0$ anneal misses near phase transitions, but against the re-traced curve it reveals no better tradeoff. For a single receiver, these results motivate $\gamma=0$ in the digital system, and the following remark explains why the term has little room to act there.

\begin{remark}[Why the channel-information term may have limited effect]
\label{rem:implication2}
Along $Y-X-Z-\Zh$, $I(\Zh;Y)\le I(X;\Zh)\le I(Z;\Zh)$~\cite{cover2006}, so maximizing the task term already pushes up an upper bound on itself and the two terms ask for much the same thing. The frontier comparison above confirms this at the level of optimizers. A term $-\gamma_eI(Z;\Zh_e)$ for an eavesdropper is not bounded by $I(\Zh;Y)$ and would restore a genuine tradeoff.
\end{remark}

\begin{figure}[t]
\centering
\includegraphics[width=\columnwidth]{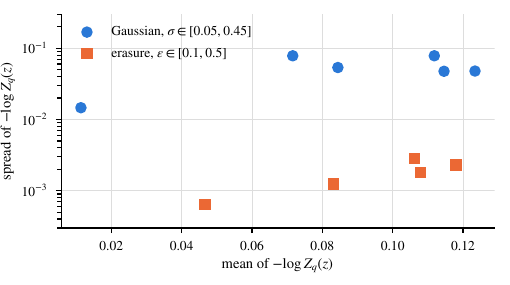}
\caption{Mean against spread of $-\log Z_q(z)$ across codewords at $\beta=6$.}
\label{fig:stability}
\end{figure}

\emph{Stability term.} Removing $\beta\log Z_q(z)$ from the update while keeping it in the objective changes the converged value by less than $5\times10^{-4}$ at $\sigma\in\{0.20,0.30,0.45\}$, by $0.004$ at $\sigma=0.15$, and by at most $0.019$ on the two cleanest channels, comparable to the variation across random restarts. The values are small because the reachable listener distributions are close, which is the regime of Lemma~\ref{lem:secondorder}. Magnitude alone does not decide the effect, because~\eqref{eq:enc2} is a Gibbs distribution and only the variation across $z$ can move it, as in Example~\ref{ex:stability}. For an erasure channel with $\epsilon=0.4$, the mean of $-\log Z_q$ is $0.118$, comparable to the largest Gaussian value of $0.123$, but its spread across codewords is $0.0023$ against $0.048$, because every codeword reaches its own output and the erasure symbol with identical weights. On the Gaussian kernel the variation is largely absorbed by the distortion. The correlation between $-\log Z_q(z)$ and $\min_x\KL{p(\cdot|x)}{\tilde q(\cdot|z)}$ is $0.82$, $0.93$, $0.91$ and $0.80$ at $\sigma=0.10$, $0.15$, $0.20$ and $0.45$, though only $0.35$ at $\sigma=0.05$ and $0.01$ at $\sigma=0.30$. Fig.~\ref{fig:stability} summarizes the distinction between magnitude and variation. These findings concern only the additive Jensen gap. The distortion is measured against the channel-averaged listener whether or not $\log Z_q$ is kept.

\emph{The tied objective.} RIB~\cite{xie2023rib} minimizes $-I(\Zh;Y)+\beta[I(X;\Zh)-I(Z;\Zh)]$, and along the chain
\begin{equation}
  I(X;\Zh)-I(Z;\Zh)=-I(Z;\Zh|X)=H(\Zh|Z)-H(\Zh|X).
  \label{eq:rib-cancel}
\end{equation}
Solving it at $\sigma=0.30$, for $\beta\in\{0.05,0.1,0.2\}$ it nearly reaches our operating point, $I(Z;\Zh)=0.846$ and $I(\Zh;Y)=0.313$ against $0.856$ and $0.306$. At $\beta=0.4$ the task information drops to $0.110$ with $I(X;\Zh)=0.263$, and at $\beta=0.8$ both $I(X;\Zh)$ and $I(\Zh;Y)$ vanish while $I(Z;\Zh)$ reaches the capacity of $0.893$ nats. By~\eqref{eq:rib-cancel}, large $\beta$ rewards encoder randomness given the source, and a source-independent capacity-achieving encoder wins once $0.893\beta$ exceeds the attainable $0.31$ nats, near $\beta=0.35$. Separate weights on $I(X;Z)$ and $I(Z;\Zh)$ avoid this mechanism. The same cancellation is what makes the tied objective tractable in~\cite{xie2023rib}, and the collapse we observe is its consequence at large $\beta$ in the present setting.

The comparison with the bottleneck already isolates the speaker, since both designs share the optimal receiver. With $\gamma$ and the stability term shown here to leave the operating point unchanged, the remaining difference lies in the channel-averaged listener $\tilde q(\cdot|z)$, against which the distortion in~\eqref{eq:enc2} is measured whatever $\gamma$ is. The gain is therefore attributable to $\tilde q$.

\section{Discussion and Limitations}
\label{sec:disc}

\subsection{What the Channel Changes}
Proposition~\ref{prop:decomp} shows that a channel does not call for a new kind of semantic decoder. The optimal receiver first inverts the channel and then applies the codeword-conditioned interpretation induced by the speaker, which confines everything channel-specific to one Bayes inversion. This invariance, however, holds for the structure of the receiver and not for the system as a whole. The best speaker depends strongly on the channel, delivering $0.507$ against $0.193$ nats at $\sigma=0.10$, and an interpreter trained for one channel therefore does not carry over to another even though the receiver structure does. The redesign takes place at the transmitter, which judges each candidate codeword against a channel-averaged listener. Lemma~\ref{lem:zq} makes the cost of this averaging explicit as a Jensen gap, and the codeword arrangements in Fig.~\ref{fig:assign} show what the redesign looks like in practice.

\subsection{When Interpretation Instability Would Matter}
The experiments indicate that interpretation instability affects the speaker only under two conditions. It must vary across codewords, since a Gibbs update absorbs constant offsets, and that variation must not already be captured by the distortion. Symmetric impairments such as the erasure channel violate the first condition however large they make the quantity, while our Gaussian kernel violates the second at most widths. Codewords near a boundary between semantic regions supply variation, but they are also the high-distortion ones, so independence from the distortion is the harder condition. Receiver-side heterogeneity is a natural candidate. If the listener's own state decides which codewords are ambiguous, two codewords that are equally good under the speaker's distortion can differ in how stably they are read, and the alignment we measured would break. The faster degradation under context mismatch on the worse channel in Fig.~\ref{fig:mismatch}(b) points in the same direction.

\subsection{Limitations and Outlook}
Several limitations qualify these conclusions. The exact solver is confined to small alphabets and returns the best of several restarts without certifying a global optimum, while the variational system reaches a stationary point of a bound. Their agreement on codebook contraction, reached by two independent computations, is the main evidence that the contraction is a property of the objective. The digital system is deliberately a minimal instance of digital task-oriented designs~\cite{xie2023rib,shao2022ib}, chosen so that each comparison isolates one design choice. Its data set is small, its constellation is fixed so that the contraction reweights a $16$-QAM grid without moving points, and its channel has no estimation error or coding across uses. Each of these extensions would change~\eqref{eq:eq-awgn} but not Proposition~\ref{prop:decomp}, which holds for an arbitrary $W$. On the theoretical side, the convergence guarantee covers $\gamma\le1$, which includes all main experiments, and Proposition~\ref{prop:mismatch} holds for a fixed encoder. The coupled regime in which the speaker adapts its codebook to a mismatched listener lies outside the proposition. Characterizing its loss, which Fig.~\ref{fig:mismatch}(b) shows to grow faster on worse channels, is left open.

These limitations also point to the most promising extensions. A multi-receiver setting, such as the eavesdropper of Remark~\ref{rem:implication2}, would give the channel-information term a genuine role and connect the formulation to physical-layer security. The plateaus in Fig.~\ref{fig:contract} raise the further question of whether a critical noise level admits a spectral description analogous to that of the classical bottleneck~\cite{wu2020learnability}.

\section{Conclusion}

We extended the SNC framework with a discrete memoryless channel between the speaker and the listener. Scoring each codeword against what the listener will read after the channel, rather than against the codeword itself, leads the speaker to give up codewords, to place the remaining ones far apart, and to merge classes in pairs when the channel is poor. This behavior appeared both in exact solutions and in a learned system without the channel-information reward, and it accounts for most of the gain over a channel-oblivious design. The two terms that the channel adds to the bottleneck update played a minor role, for reasons traced to the data processing inequality and to the alignment between instability and distortion. We expect them to matter once the listener's own state, or a second receiver, decides which codewords are ambiguous.

% ------------------------------------------------------------------
% TODO (author): IEEE requires disclosure of AI-generated content in
% the Acknowledgment section. Decide whether this applies and, if so,
% state the AI system, the sections involved, and the level of use.
% \section*{Acknowledgment}
% ------------------------------------------------------------------

%%APXBEGIN
\appendices
\section{Proofs}
\subsection{Proof of Lemma~\ref{lem:zq}}
Expanding the left-hand side and exchanging the sums gives
\begin{align}
&\sum_y p(y|x)\log p(y|x)\nonumber\\
&\quad-\sum_y p(y|x)\sum_{\zh}W(\zh|z)\log q(y|\zh)\nonumber\\
&=\sum_y p(y|x)\log\frac{p(y|x)}{\tilde q_u(y|z)}.
\end{align}
Substituting $\tilde q_u(y|z)=Z_q(z)\tilde q(y|z)$ yields~\eqref{eq:zqfact}. By the weighted arithmetic--geometric mean inequality,
\begin{equation}
\tilde q_u(y|z)\le\sum_{\zh}W(\zh|z)q(y|\zh).
\end{equation}
Summing over $y$ gives $Z_q(z)\le1$. Under the positivity assumption, equality holds exactly when all positively weighted listener distributions coincide.

\subsection{Proof of Lemma~\ref{lem:secondorder}}
The definition of $\bar q_z$ implies $\sum_{\zh}W(\zh|z)\epsilon_{y\zh}=0$. Thus, by Taylor expansion,
\begin{align}
\log\tilde q_u(y|z)
&=\log\bar q_z(y)+\sum_{\zh}W(\zh|z)\log(1+\epsilon_{y\zh})\nonumber\\
&=\log\bar q_z(y)-\frac12\sum_{\zh}W(\zh|z)\epsilon_{y\zh}^2+O(\epsilon^3).
\end{align}
Exponentiating and summing over $y$ yields
\begin{equation}
Z_q(z)=1-\frac12\sum_y\bar q_z(y)
\sum_{\zh}W(\zh|z)\epsilon_{y\zh}^2+O(\epsilon^3).
\end{equation}
Taking $-\log$ and using the definition of $\chi^2$ gives~\eqref{eq:secondorder}. In the two-output case, substituting $q_1-\bar q_z=(1-\lambda)(q_1-q_2)$ and $q_2-\bar q_z=-\lambda(q_1-q_2)$ gives the stated expression.

\subsection{Proof of Lemma~\ref{lem:dchan}}
Write $I(Z;\Zh)=\sum_{z',\zh}p(z')W(\zh|z')\log\frac{W(\zh|z')}{\pzh}$ and differentiate with respect to $p(z)$ with $W$ fixed. The explicit dependence contributes $\sum_{\zh}W(\zh|z)\log\frac{W(\zh|z)}{\pzh}=\KL{W(\cdot|z)}{\pzh}$. The implicit dependence through the output marginal, with $\partial \pzh/\partial p(z)=W(\zh|z)$, contributes
\begin{equation}
  -\sum_{\zh}\frac{W(\zh|z)}{\pzh}\sum_{z'}p(z')W(\zh|z')
  = -\sum_{\zh}W(\zh|z) = -1.
\end{equation}
The second identity follows from the chain rule with $\partial p(z')/\partial\Enc = p(x)\delta_{zz'}$.

\subsection{Proof of Theorem~\ref{thm:main}}
We take the three blocks in turn. The variable $r$ enters $\widetilde{\mathcal{L}}$ only through $F_1$, where it appears as $-\sum_{x,z}p(x)\Enc\log r(z)$, which is convex in $r$ on the simplex, so a stationary point in that block is a minimizer and Lemma~\ref{lem:comp} identifies it as~\eqref{eq:r}. The same argument applies to $q$, which enters only through $F_3$ as $-\beta\sum_{\zh,y}p(\zh,y)\log q(y|\zh)$, so Lemma~\ref{lem:task} gives $q=p(y|\zh)$ and Proposition~\ref{prop:decomp} rewrites it as~\eqref{eq:q}.

For~\eqref{eq:enc}, fix $r$ and $q$ at these values and differentiate the three parts of~\eqref{eq:surrogate}.

\noindent\emph{Compression part.} Differentiating $F_1$ directly,
\begin{equation}
  \frac{\partial F_1}{\partial\Enc} = p(x)\Big[\log\frac{\Enc}{r(z)}+1\Big].
  \label{eq:d1}
\end{equation}

\noindent\emph{Channel part.} By Lemma~\ref{lem:dchan},
\begin{equation}
  \frac{\partial}{\partial\Enc}\big[-\gamma I(Z;\Zh)\big]
  = -\gamma p(x)\Big[\KL{W(\cdot|z)}{\pzh}-1\Big].
  \label{eq:d2}
\end{equation}

\noindent\emph{Task part.} From~\eqref{eq:joint}, $p(\zh,y)=\sum_{x',z'}p(x',y)p(z'|x')W(\zh|z')$, hence $\partial p(\zh,y)/\partial\Enc = p(x,y)W(\zh|z)$. With $q$ fixed,
\begin{align}
  \frac{\partial F_3}{\partial\Enc}
  &= -\beta p(x)\sum_{\zh}W(\zh|z)\sum_y p(y|x)\log\frac{q(y|\zh)}{p(y)}.
\end{align}
Decompose $\log\frac{q(y|\zh)}{p(y)}=\log\frac{q(y|\zh)}{p(y|x)}+\log\frac{p(y|x)}{p(y)}$. The first piece contributes $-\KL{p(\cdot|x)}{q(\cdot|\zh)}$ after summing over $y$. The second contributes $\KL{p(\cdot|x)}{p(\cdot)}$, which depends on neither $\zh$ nor $z$ and so passes through the average over $W(\cdot|z)$ unchanged. Therefore
\begin{align}
  \frac{\partial F_3}{\partial\Enc}
  &= \beta p(x)\Ex{W(\cdot|z)}{\KL{p(\cdot|x)}{q(\cdot|\zh)}}\nonumber\\
  &\quad -\beta p(x)\KL{p(\cdot|x)}{p(\cdot)}.
  \label{eq:d3}
\end{align}

\noindent\emph{Stationarity.} Introduce multipliers $\lambda_x$ for $\sum_z\Enc=1$ and set the sum of~\eqref{eq:d1},~\eqref{eq:d2} and~\eqref{eq:d3} plus $\lambda_x$ to zero. Since $p(x)>0$ we divide by $p(x)$. The terms $+1$, $+\gamma$, $-\beta\KL{p(\cdot|x)}{p(\cdot)}$ and $\lambda_x/p(x)$ do not depend on $z$ and collect into a constant $\mu_x$, giving
\begin{align}
  \log\frac{\Enc}{r(z)}
  &= \gamma\KL{W(\cdot|z)}{\pzh}\nonumber\\
  &\quad - \beta\Ex{W(\cdot|z)}{\KL{p(\cdot|x)}{q(\cdot|\zh)}} + \mu_x.
\end{align}
Exponentiating, using $r(z)=p(z)$, and absorbing $e^{\mu_x}$ into the normalization yields~\eqref{eq:enc}. Substituting~\eqref{eq:zqfact} gives~\eqref{eq:enc2}. Interior points satisfy $\Enc>0$, so every logarithm above is well defined. The substitution also requires the positivity condition of Lemma~\ref{lem:zq}. Assume without loss of generality that $p(y)>0$ for all $y$. For any $\zh$ with $\pzh>0$, choose $z$ with $W(\zh|z)>0$ and $x$ with $p(x,y)>0$. Then $p(\zh,y)\ge p(x,y)\Enc W(\zh|z)>0$, so $q(y|\zh)=p(y|\zh)>0$ for every $y$.

\subsection{Proof of Proposition~\ref{prop:mono}}
For (i), note that $\sum_{x,z}p(x)\Enc\log\Enc=-H(Z|X)$. Gibbs' inequality gives $-\sum_zp(z)\log r(z)\ge H(Z)$ and $-\sum_{z,\zh}p(z,\zh)\log\phi(z|\zh)\ge H(Z|\Zh)$, with equality at $r=p(z)$ and $\phi=p(z|\zh)$. Lemma~\ref{lem:task} gives $F_3\ge-\beta I(\Zh;Y)$, with equality at $q=p(y|\zh)$. Since $1-\gamma\ge0$ and $\gamma\ge0$, adding these bounds and applying~\eqref{eq:entropy-decomp} gives (i).

For (ii), the marginals $p(z)$, $p(z,\zh)$ and $p(\zh,y)$ are affine in $\Enc$. With $(r,\phi,q)$ fixed, $J$ is therefore a strictly convex negative conditional entropy plus a linear function of $\Enc$. Its stationarity condition, derived as in the proof of Theorem~\ref{thm:main}, is
\begin{align}
\log\Enc&=(1-\gamma)\log r(z)+\gamma\sum_{\zh}W(\zh|z)\log\phi(z|\zh)\nonumber\\
&\quad-\beta\Ex{W(\cdot|z)}{\KL{p(\cdot|x)}{q(\cdot|\zh)}}+c_x,
\end{align}
where $c_x$ does not depend on $z$. At $\phi=p(z|\zh)=W(\zh|z)p(z)/\pzh$, the channel sum equals $\KL{W(\cdot|z)}{\pzh}+\log p(z)$. With $r=p(z)$, the condition becomes~\eqref{eq:enc}. Consequently, $J=\sum_xp(x)\KL{\Enc}{p^{\mathrm{BA}}(\cdot|x)}+C$ for a constant $C$. Along the path~\eqref{eq:damp}, write $T=\log(p^{\mathrm{BA}}/p^k)$. The derivative of $\KL{p^\eta}{p^{\mathrm{BA}}}$ with respect to $\eta$ is $-(1-\eta)\mathrm{Var}_{p^\eta}(T)\le0$ for each $x$. Hence $J[p^{k+1}]\le J[p^k]$, strictly unless $p^{\mathrm{BA}}=p^k$. By (i), $\mathcal L[p^{k+1}]\le J[p^{k+1}]\le J[p^k]=\mathcal L[p^k]$.

For (iii), the argument of (ii) with $\eta=1$ gives
$\mathcal L[p^k]-\mathcal L[p^{k+1}]\ge\sum_xp(x)\KL{p^k(\cdot|x)}{p^{\mathrm{BA}}(\cdot|x)}$. Proposition~\ref{prop:dc} makes the objective bounded below, so the right-hand side is summable and tends to zero. The map $p^k\mapsto p^{\mathrm{BA}}$ is continuous on the interior of $\Delta$, by the positivity argument in the proof of Theorem~\ref{thm:main}. Any interior accumulation point is therefore a fixed point of this map, which is~\eqref{eq:enc}.

\subsection{Proof of Proposition~\ref{prop:mismatch}}
Identity~\eqref{eq:excess} is Lemma~\ref{lem:task} with $q=q_L$. For~\eqref{eq:mismatch}, let $P$ and $P_L$ denote the joints on $(X,Y,Z,\Zh)$ built from $p$ and $p_L$ using the same encoder and the same channel. Their conditionals $\Enc W(\zh|z)$ are identical, so the chain rule for divergence~\cite{cover2006} gives $\KL{P}{P_L}=\KL{p(x,y)}{p_L(x,y)}$ exactly. Marginalizing to $(Y,\Zh)$ is a deterministic map, so the data processing inequality for divergence gives $\KL{P_{Y\Zh}}{P_{L,Y\Zh}}\le\KL{P}{P_L}$. Applying the chain rule again,
\begin{align}
  \KL{P_{Y\Zh}}{P_{L,Y\Zh}}
  &= \KL{P_{\Zh}}{P_{L,\Zh}}\nonumber\\
  &\quad + \sum_{\zh}\pzh\,\KL{p(\cdot|\zh)}{p_L(\cdot|\zh)},
\end{align}
and $p_L(y|\zh)=q_L(y|\zh)$ by Proposition~\ref{prop:decomp} applied under $p_L$. Dropping the nonnegative first term yields~\eqref{eq:mismatch}.

%%APXEND

\bibliographystyle{IEEEtran}
\bibliography{refs}

\end{document}